\documentclass[conference]{IEEEtran}
\IEEEoverridecommandlockouts    

\usepackage{multirow}
\usepackage{lipsum}
\usepackage{amsmath}
\usepackage{amssymb}
\usepackage[ruled,vlined]{algorithm2e}
\usepackage{graphicx}
\usepackage{booktabs}
\graphicspath{{./Figures/}}
\usepackage{flushend}

\title{\LARGE Modeling Human Highway-Merging Decisions as \\ Gaze-Dependent Evidence Accumulation}

\author{
	\parbox{\textwidth}{%
		\centering
		Muhammad Akmal Mohammed Zaffir$^{1}$, Takahiro Wada$^{1}$, Arkady Zgonnikov$^{2}$%
	}%
    \thanks{This work was supported by JST SPRING, Grant Number JPMJSP2140. This work was conducted while Muhammad Akmal Mohammed Zaffir was a visiting PhD researcher at the Dept. of Cognitive Robotics, Delft University of Technology.}%
    \thanks{$^{1}$Muhammad Akmal Mohammed Zaffir and Takahiro Wada are with the Div. of Information Science, Nara Institute of Science and Technology, Ikoma, Nara, Japan {\tt\small muhammad.akmal\_bin.mb5@is.naist.jp, t.wada@is.naist.jp}}%
    \thanks{$^{2}$Arkady Zgonnikov is with the Dept. of Cognitive Robotics, Delft University of Technology, Delft, Netherlands {\tt\small a.zgonnikov@tudelft.nl}}%
}
\begin{document}
	
	\maketitle
	\thispagestyle{empty}
	\pagestyle{empty}
	
	\begin{abstract}
		Models of human driver behavior support the development and testing of advanced driver assistance and automated driving systems, from interaction-aware planning to safety validation in simulation. Drift-diffusion models (DDMs), which describe decision-making as the accumulation of noisy evidence, are a promising tool for modeling human drivers' decisions and response times across a variety of safety-critical traffic scenarios. However, existing driving DDMs typically derive evidence from a single source and assume that drivers continuously perceive all relevant information. This limits the application of DDMs to scenarios such as highway merging, where drivers must switch their gaze between 
        the side mirror (which conveys the kinematics of the target-lane vehicle) and the front view (which conveys the remaining time in the merging lane). This paper presents a novel DDM that incorporates gaze as an input to the driver's decision-making process. In our model, the drift rate is jointly determined by two evidence sources, with a gaze-gating mechanism that weights each source according to whether it is currently attended. We evaluate the model on the Now-or-Never dataset, which contains over 8,600 human highway merging decisions from a video-based eye-tracking experiment. The proposed model outperforms simpler variants in capturing the joint distributions of decisions and response times, and explains the empirical observation that, under time pressure, reduced mirror glancing is associated with more assertive merging decisions. 
        These findings highlight the importance of accounting for visual attention in models of driver decision-making, and pave the way for gaze-aware driver models that support the development and testing of ADAS and ADS in scenarios with divided attention.
    \end{abstract}
	
	\section{Introduction}
	\label{sec:introduction}
    Models of human driving behavior underpin the design, operation, and validation of advanced driver assistance systems (ADAS) and automated driving systems (ADS). 
    On the road, these systems must anticipate the actions of surrounding drivers, whose intentions cannot be observed directly~\cite{Bhattacharyya2020ATA}, which requires driver models for interaction-aware planning~\cite{Sadigh2016planning, Schwarting2018planning}. Before deployment, they are tested in simulations populated with models of human road users~\cite{Riedmaier2020survey, Feng2023dense}, and their performance is benchmarked against models of careful-and-competent human driving~\cite{Mattas2022DriverModels, Bargman2025HumanBehaviorModels}. And when a system assists rather than replaces the driver, a model of that driver allows the assistance to be adapted to the individual~\cite{lefevre2015driver}.
    
    Most existing human driver models fall into two broad families: rule-based models, which describe observable behavior using hand-crafted equations~\cite{treiber2006understanding, Kesting2007MOBIL}, and learning-based models, which learn behavior directly from large driving datasets~\cite{Deo2018convolutional, suehiro2019assistance} or through reward-based learning~\cite{Kuefler2017imitating, cornelisse2024humancompatibledrivingpartnersdataregularized}. Although both approaches can accurately reproduce observed driver behavior, neither explicitly represents how humans integrate the perceived information and commit to a decision over time, which is crucial for applications of human models in safety-critical situations.
    
    Evidence accumulation models have recently emerged as an alternative approach to driver modeling~\cite{bontje2026knowingmoveevidenceaccumulation}: they explicitly model the cognitive process underlying decision making, thereby providing a more detailed understanding of observed behaviors. The drift-diffusion model (DDM) is one of the most commonly used evidence accumulation model~\cite{ratcliff1978theory, ratcliff2008diffusion}. In the DDM, noisy evidence accumulates over time until it reaches one of two decision boundaries, so the model jointly predicts the choice and response time (Fig.~\ref{fig:example process model}a). Its parameters, such as the drift rate, boundary separation, and non-decision time, are interpretable in terms of cognitive processes. In traffic research, DDMs have been applied to various scenarios, such as left-turn gap acceptance~\cite{zgonnikov2024should, bontje2024how}, overtaking \cite{mohammad2023modeling}, and pedestrian road-crossing~\cite{pekkanen2022variable}. These models account for both decision outcomes and response time distributions, and have been shown to predict driver behavior more accurately than deterministic kinematics models (e.g., the intelligent driver model~\cite{treiber2006understanding})
    in high-risk scenarios~\cite{huang2025understanding}.

    However, existing driving DDMs do not account for where drivers look: they treat all decision-relevant information as continuously available to the driver. Technically, this assumption enters DDMs through the drift rate, which is in existing models computed from the kinematic state of the traffic scene regardless of the driver's gaze. The assumption is reasonable in the scenarios studied in the literature so far, where evidence comes from a single interaction target that remains in view (e.g., an oncoming vehicle in left-turn gap acceptance~\cite{zgonnikov2024should}). It breaks down, however, when a decision depends on several spatially separated sources. In highway merging, for instance, drivers must weigh the gap to the target-lane vehicle behind them against the remaining time before the merging lane ends (the time budget)~\cite{zgonnikov2026now}. The former is visible only in the side mirror and the latter only in the front view, so only one can be attended at a time. Previously, gaze behavior has been linked to merging decisions under high time pressure~\cite{zgonnikov2026now}, but this link has not been modeled. Gaze-dependent evidence accumulation models do exist in basic cognitive science~\cite{krajbich2010visual, yang2023dynamic}, but they are limited to simple choices between static items on a computer screen; such models have not been applied to driving. Hence, it remains unclear whether and how gaze influences evidence accumulation in dynamic driving decisions, where each source continues to evolve while the driver looks elsewhere.
    
\begin{figure}
        \centering
        \includegraphics[width=1.0\linewidth]{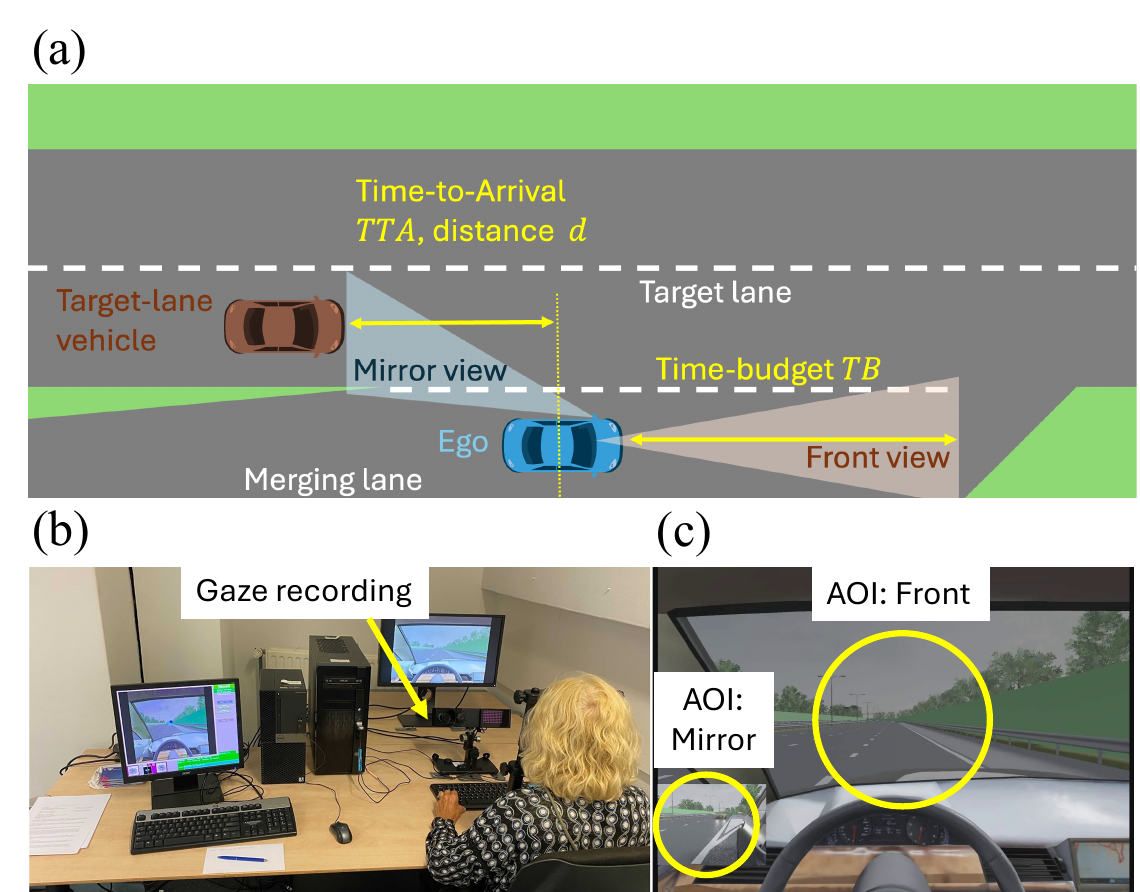}
        \caption{(a) Highway-merging scenario of the Now-or-Never dataset. The driver of the ego vehicle in the merging lane judges the gap to the approaching target-lane vehicle (distance $d$, time-to-arrival $\mathrm{TTA}$) through the side mirror, and the remaining time budget $\mathrm{TB}$ until the end of the merging lane through the front view. (b) Experimental setup used in~\cite{zgonnikov2026now}. (c) Snapshot of the first-person-view video shown to participants.}
        \label{fig:setups}
    \end{figure}

    In this study, we address this limitation by developing a gaze-dependent DDM for highway merging gap-acceptance decisions, using the previously collected Now-or-Never dataset~\cite{zgonnikov2026now}. In the proposed model, evidence from the target-lane vehicle (observed through the side mirror; Fig.~\ref{fig:setups}c, AOI: Mirror) and from the merging-lane time budget (observed through the front view; Fig.~\ref{fig:setups}c, AOI: Front) jointly determines the drift rate, while the decision boundaries also collapse with the time budget~\cite {zgonnikov2024should, bontje2024how, mohammad2023modeling}. We equip the model with a gaze-dependent gating mechanism that weights the evidence from each source according to whether it is attended. We evaluate the model by fitting it to more than 8,600 human decisions from a video-based highway-merging experiment, and testing whether it reproduces the key empirical patterns, including the link between gaze sampling, decisions, and response timing. 
    

	
	\section{Methods}
	\label{sec:methods}

    \subsection{Dataset}
    \label{subsec:datasets}
    We used the Now-or-Never dataset~\cite{zgonnikov2026now}, which contains gap-acceptance decisions, response times (RTs), and eye-tracking data from a video-based highway merging experiment. In that experiment, 24 participants watched first-person videos of an ego vehicle driving in a merging lane at a constant speed while a target-lane vehicle approached from behind, also at constant speed (Fig.~\ref{fig:setups}a). Participants indicated by key press whether they would accept the gap (merge in front of the target-lane vehicle) or reject the gap (wait for the target-lane vehicle to pass). The target-lane vehicle was visible only in the side mirror, and the remaining length of the merging lane only in the front view (Fig.~\ref{fig:setups}b). 

    Three quantities were varied (at video onset) in a $2\times3\times2$ within-subject design: the time-to-arrival (TTA) of the target-lane vehicle (4 or 6~s), its distance to the ego vehicle (20, 30, or 40~m), and the time budget (TB), i.e., the remaining time before the merging lane ended (4 or 6~s). Constant speed for each vehicle was then determined based on TTA, distance, and TB. Each condition was repeated 30 times per participant, resulting in 360 decisions per participant. We refer the reader to~\cite{zgonnikov2026now} for details of the experimental setup and procedure.

    We used the data as preprocessed in the original study. For each trial, the dataset provides the decision (accept/reject gap), the response time (RT) measured from video onset, and time series of participants' gaze for each trial (at 100~Hz). In the gaze data, each sample between video onset and the response is assigned to one of three areas of interest (AOIs): mirror, front, or other, with blinks coded as other. After the exclusion of 6 trials without a response, the dataset contains 8,634 trials.
    
    \subsection{Drift-diffusion model of merging decisions (without gaze)}
    \label{subsec:model}

    Before introducing gaze-dependent DDM, we established a baseline DDM of merging decisions. Because previous works have not investigated how the time budget affects the decision process, we considered twelve model variants. All variants share the core accumulation process but differ in how time budget affects the drift rate and the decision boundaries, as well as in the starting point. 
    
    \begin{figure}
        \centering
        \includegraphics[width=\linewidth]{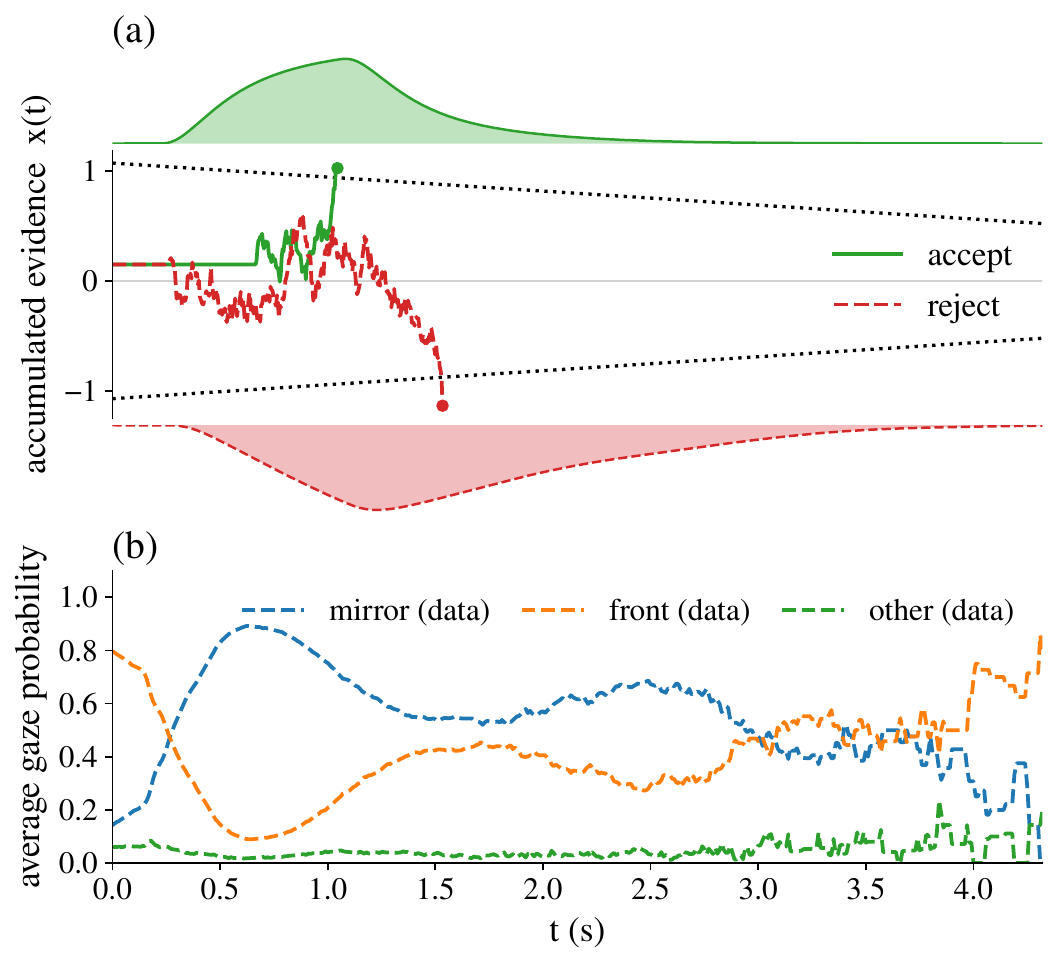}
        \caption{(a) Example decision process of the DDM. After a randomly sampled non-decision time, the model starts accumulating evidence $x(t)$. The starting value of $x$ -- initial bias -- is a free parameter of the model. Influenced by the information sampled from the environment (TTA, distance, time budget) and, in the gaze-gated version of the model, the gazed area of interest, the evidence accumulates until it reaches the upper (accept) or lower (reject) boundary. Dotted lines show the boundary collapsing as the time budget runs out. The shaded curves show the model’s predicted response-time distributions for accept (top) and reject (bottom) decisions. (b) Average probability of looking at the mirror, front view, and other areas over time, observed in the eye-tracking data~\cite{zgonnikov2026now}.}
        \label{fig:example process model}
    \end{figure}

    \subsubsection*{Common framework} 
    In all variants, a decision variable $x(t)$ accumulates noisy evidence over time (Fig.~\ref{fig:example process model}a) until it reaches the upper boundary, corresponding to accepting the gap, or the lower boundary, corresponding to rejecting it (Fig.~\ref{fig:example process model}a):

    \begin{equation}
        dx = v(t)\,dt + \sigma\,dW(t), \qquad x(0) = z,
        \label{eq:ddm}
    \end{equation}
    where $v(t)$ is the drift rate, $W(t)$ is a Wiener process with noise magnitude $\sigma$ (fixed to 1), and $z$ is the starting point (initial bias). A non-decision time, accounting for sensory encoding and motor execution, was drawn from a uniform distribution centered on $t_{nd}$ with half-width $s_{nd}$.

    \subsubsection*{Drift rate: with or without time budget?} 
    We considered two alternative forms. In the kinematics-only form, following~\cite{zgonnikov2024should}, the baseline drift rate depends only on the kinematics of the target-lane vehicle.
    \begin{equation}
        v(t) = \alpha\,\big(\mathrm{TTA}(t) + \beta d(t) - \theta_\mathrm{crit}\big)
    \end{equation}
    where $\alpha$ is the sensitivity coefficient of the drift, $\beta$ weights the distance $d(t)$ relative to $\mathrm{TTA}(t)$, and $\theta_\mathrm{crit}$ is a critical value at which accepting and rejecting are equally supported. 
    Because the probability of accepting the gap is lower for longer time budgets~\cite{zgonnikov2026now}, we tested a second drift form which includes the time budget as follows:
    \begin{equation}
        v(t) = \alpha\,\big(\mathrm{TTA}(t) + \beta d(t) - \delta\,\mathrm{TB}(t)- \theta_\mathrm{crit}\big),
    \end{equation}
    where $\delta$ weights the remaining time budget $\mathrm{TB}(t)$

    \subsubsection*{Starting point: bias or no bias?} Two starting points $z$ of the decision variable were considered: either fixed at 0 or fitted as a free parameter. 
    
    \subsubsection*{Decision boundaries: constant or collapsing?} Next, to test how the time pressure imposed by the approaching end of the merging lane affects the decision boundary, three variants of the boundaries were designed: a) constant, $b(t) = \pm b_0$, b) linearly collapsing,
    \begin{equation}
        b(t) = \pm\big(b_0 + \lambda\, \mathrm{TB}(t)\big), \quad \lambda>0,
        \label{eq:linear}
    \end{equation}
    and c) exponentially collapsing,
    \begin{equation}
        b(t) = \pm\big(b_0\, e^{r\, \mathrm{TB}(t)}\big),\quad r>0,
        \label{eq:exponential}
    \end{equation}
    where $\lambda$ and $r$ determine how quickly the boundaries collapse as the remaining time budget $\mathrm{TB}(t)$ decreases.

    \emph{Model variants and fitting.} Crossing the two drift forms, two starting-point options, and three boundary forms yielded twelve variants (M1--M12, Table~\ref{tab:model_comparison}). The models were implemented in PyDDM~\cite{shinn2020flexible}, which computes the predicted choice and RT distributions by numerically solving the Fokker–Planck equation. Each model was fitted to the data pooled across participants (i.e., a single set of parameters characterized the average participant) by maximum likelihood (negative log-likelihood) using differential evolution. The variants were compared using the Akaike information criterion (AIC) and the Bayesian information criterion (BIC). Both penalize the number of free parameters (BIC more strongly) so a more complex variant is preferred only if its improvement in fit outweighs its added flexibility. The best-fitting variant was selected as the basis for the gaze-gated model.
    
    \subsection{Gaze-gated model}
    \label{subsec:gaze}
    The models in Section~\ref{subsec:model} assume that both evidence sources are continuously available to the driver. In the merging task, however, the target-lane vehicle is visible only in the side mirror and the remaining merging lane only in the front view, so the driver can sample only one source at a time. To account for this, we extended M10, the best-fitting variant among M1--M12 (Section~\ref{subsec:modelcompare}), with a gaze-dependent gating mechanism.


    \subsubsection*{Gating mechanism} Let $a_i(t) \in \{0, 1\}$ indicate whether gaze is on evidence source $i \in \{m, f\}$ (mirror or front view) at time $t$; both are zero when gaze is elsewhere. Then, the gate for source $i$ is
    \begin{equation}
    \label{eq:g_i}
      g_i(t) = a_i(t) + \eta_i\big(1 - a_i(t)\big), \qquad \eta_i \in [0, 1],
    \end{equation}
    so that evidence counts fully ($g_i(t)=1$) when the source is attended and is discounted by $g_i(t)=\eta_i$ when it is not. The parameter $\eta_i$ is analogous to the discount on unattended information in the attentional DDM~\cite{krajbich2010visual, yang2023dynamic}, but is estimated separately for each of the two dynamic evidence sources. The gates enter the drift rate as
    \begin{equation}
        \begin{split}
            v(t) = \alpha\Big[&g_m(t)\big(\mathrm{TTA}(t) + \beta d(t) - \theta_{\mathrm{crit},m}\big) \\
            &- g_f(t)\big(\delta\,\mathrm{TB}(t) - \theta_{\mathrm{crit},f}\big)\Big].
        \end{split}
    \end{equation}
    Because each gate scales its entire term, the critical value $\theta_{\mathrm{crit}}$ is split into $\theta_{\mathrm{crit},m}$ and $\theta_{\mathrm{crit},f}$, giving each source its own reference point. For $\eta_m = \eta_f = 1$, the model reduces to M10 with $\theta_\mathrm{crit} = \theta_{\mathrm{crit},m} - \theta_{\mathrm{crit},f}$; gating thus adds three free parameters. The starting point, boundaries, and non-decision time are as in M10.

    \subsubsection*{Fitting with condition-averaged gaze} Fitting the model to each trial's own gaze sequence would make every one of the 8,634 trials a separate condition in PyDDM, which is computationally impractical. For fitting, we therefore replaced $a_i(t)$ in Eq.~\eqref{eq:g_i} with its average $p_i(t)$: the proportion of trials in the same condition still undecided at time $t$ in which gaze was on source $i$ (Fig.~\ref{fig:example process model}b). 
    The gate then represents the \textit{expected} weight of source $i$ at time $t$ during fitting. We used a single gate curve, averaged over the entire dataset; this reduces the computational demands of fitting a model with gaze-dependent drift rate. The model was thus fitted with the same procedure as in Section~\ref{subsec:model}.
    
    \subsubsection*{Trial-level evaluation} To evaluate the model at the level of individual trials (the analysis behind Fig.~\ref{fig:p_vs_RT_mirror_dwell}), the fitted parameters were used to predict each trial's choice with the gate computed from $a_i(t)$ in Eq.~\eqref{eq:g_i} representing that trial's actual gaze sequence.
    
	\section{Results}
	\label{sec:results}


    \begin{table}[!t]
    \centering
    \caption{Model comparison. TB: time budget in the drift rate; \\ $z$: starting point fitted; $k$: free parameters. \\ Bold: best; underlined: second-best values.}
    \label{tab:model_comparison}
    \footnotesize
    \setlength{\tabcolsep}{3pt}
    \begin{tabular*}{\columnwidth}{@{\extracolsep{\fill}}lcclcccc@{}}\toprule
        Model & TB & $z$ & $b(t)$ & $k$ & NLL\,$\downarrow$ & AIC\,$\downarrow$ & BIC\,$\downarrow$\\\midrule
        \multicolumn{8}{@{}l}{\emph{Models without gaze}}\\
        \hspace{0.5em}M1 & -- & -- & Constant & 6 & 11290 & 22591 & 22634 \\
        \hspace{0.5em}M2 & -- & \checkmark & Constant & 7 & 11199 & 22411 & 22460 \\
        \hspace{0.5em}M3 & -- & -- & Linear & 7 & 11160 & 22335 & 22385 \\
        \hspace{0.5em}M4 & -- & \checkmark & Linear & 8 & 11058 & 22133 & 22189 \\
        \hspace{0.5em}M5 & -- & -- & Exponential & 7 & 11164 & 22343 & 22392 \\
        \hspace{0.5em}M6 & -- & \checkmark & Exponential & 8 & 11062 & 22141 & 22197 \\
        \hspace{0.5em}M7 & \checkmark & -- & Constant & 7 & 11254 & 22522 & 22572 \\
        \hspace{0.5em}M8 & \checkmark & \checkmark & Constant & 8 & 11139 & 22294 & 22350 \\
        \hspace{0.5em}M9 & \checkmark & -- & Linear & 8 & 11136 & 22289 & 22345 \\
        \hspace{0.5em}M10 & \checkmark & \checkmark & Linear & 9 & \underline{10996} & \underline{22009} & \underline{22073} \\
        \hspace{0.5em}M11 & \checkmark & -- & Exponential & 8 & 11141 & 22297 & 22354 \\
        \hspace{0.5em}M12 & \checkmark & \checkmark & Exponential & 9 & 11001 & 22019 & 22083 \\
        \addlinespace
        \multicolumn{8}{@{}l}{\emph{Model with gaze gating}}\\
        \hspace{0.5em}M10 + gaze & \checkmark & \checkmark & Linear & 12 & \textbf{10818} & \textbf{21660} & \textbf{21745} \\
        \bottomrule
    \end{tabular*}
\end{table}
    
    \subsection{Model comparison}
    \label{subsec:modelcompare}
    The comparison of models without gaze (M1--M12) revealed that including time budget in the drift rate, considering a non-zero starting point, and introducing collapsing boundaries all improved the fit (Table~\ref{tab:model_comparison}). Including the time budget in the drift rate reduced AIC by 46--124 across the six boundary/bias combinations, with the smallest gain for the linear or exponential boundary without bias (M3 vs.\ M9, M5 vs.\ M11; $\Delta\mathrm{AIC}=46$ in both cases) and the largest for the linear boundary with bias (M4 vs.\ M10; $\Delta\mathrm{AIC}=124$); for the constant boundary the reduction was 69 without bias (M1 vs.\ M7) and 117 with bias (M2 vs.\ M8). Adding a starting-point bias reduced AIC by 180--280 across all six model pairs. Incorporating a collapsing boundary produced the largest improvement among the non-gated variants, reducing AIC by 225--285. The linear-boundary model outperformed the exponential one consistently, regardless of whether the time budget was included in the drift: with bias (M10 vs.\ M12, $\Delta\mathrm{AIC} = 10$; M4 vs.\ M6, $\Delta\mathrm{AIC} = 8$) and without it (M9 vs.\ M11, $\Delta\mathrm{AIC} = 8$; M3 vs.\ M5, $\Delta\mathrm{AIC} = 8$). The difference was small because, with the estimated collapse rate ($r = 0.09$ in M12), the exponential boundary was nearly linear. Overall, M10 had the lowest AIC and BIC among the non-gated variants and was used as the basis for the gaze-gated model.

    Adding the gaze-gating mechanism to M10 produced the largest improvement compared to the other variants. Despite three additional parameters, the gaze-gated model reduced AIC by 349 and BIC by 328 relative to M10. As the model is nested within M10, a likelihood-ratio test confirmed that this improvement was significant ($\chi^2(3) = 355.2$, $p < 0.001$).

    \subsection{Parameter estimates}
    \label{subsec:params}

    \begin{table}[t]
        \centering
        \caption{Parameters of M10 and its gaze-gated version.}
        \label{tab:params}
        \footnotesize
        \setlength{\tabcolsep}{3pt}
        \begin{tabular*}{\linewidth}{@{\extracolsep{\fill}}llcc}
        \toprule
        Param. & Description & M10 & Gaze-gated M10 \\
        \midrule
        \multicolumn{4}{@{}l}{\emph{Drift rate}}\\
        $\alpha$          & sensitivity to evidence                  & $0.532$ & $1.043$ \\
        $\beta$           & weight of distance $d$ (s/m)                    & $0.027$ & $0.036$ \\
        $\delta$          & weight of time budget $\mathrm{TB}$                   & $0.245$ & $0.093$ \\
        $\theta_\mathrm{crit}$   & zero-drift point (s)                      & $3.560$ & --\\
        $\theta_{\mathrm{crit},m}$ & zero-drift point: mirror (s)             & -- & $6.505$ \\
        $\theta_{\mathrm{crit},f}$ & zero-drift point: front (s)              & -- & $1.512$ \\
        $\eta_m$        & unattended weight: mirror            & --    & $0.000$ \\
        $\eta_f$        & unattended weight: front             & --    &  $0.999$ \\
        \addlinespace
        \multicolumn{4}{@{}l}{\emph{Boundaries and starting point}}\\
        $b_0$             & boundary height at ego lane end & $0.676$ & $0.631$ \\
        $\lambda$         & collapsing rate (s$^{-1}$)               & $0.097$ & $0.110$ \\
        $z$             & starting point bias                  & $0.215$ & $0.144$ \\
        \addlinespace
        \multicolumn{4}{@{}l}{\emph{Non-decision time}}\\
        $t_{nd}$          & non-decision time distribution mean (s)         & $0.682$ & $0.698$ \\
        $s_{nd}$          & non-decision time distribution half-width (s)                & $0.466$ & $0.482$ \\
        \midrule
        $k$               & free parameters               & 9     & 12 \\
        \bottomrule
        \end{tabular*}
    \end{table}

    Table~\ref{tab:params} shows the parameter estimates of M10 and the gaze-gated model. The gating parameters $\eta_m$ and $\eta_f$ were estimated at 0.000 and 0.999, respectively. Therefore, in the gaze-gated model, evidence on the target-lane vehicle contributed to the decision only when the side mirror was attended, whereas evidence on the remaining merging lane contributed fully regardless of where the participants looked.

    \begin{figure}[!t]
        \centering
        \includegraphics[width=\linewidth]{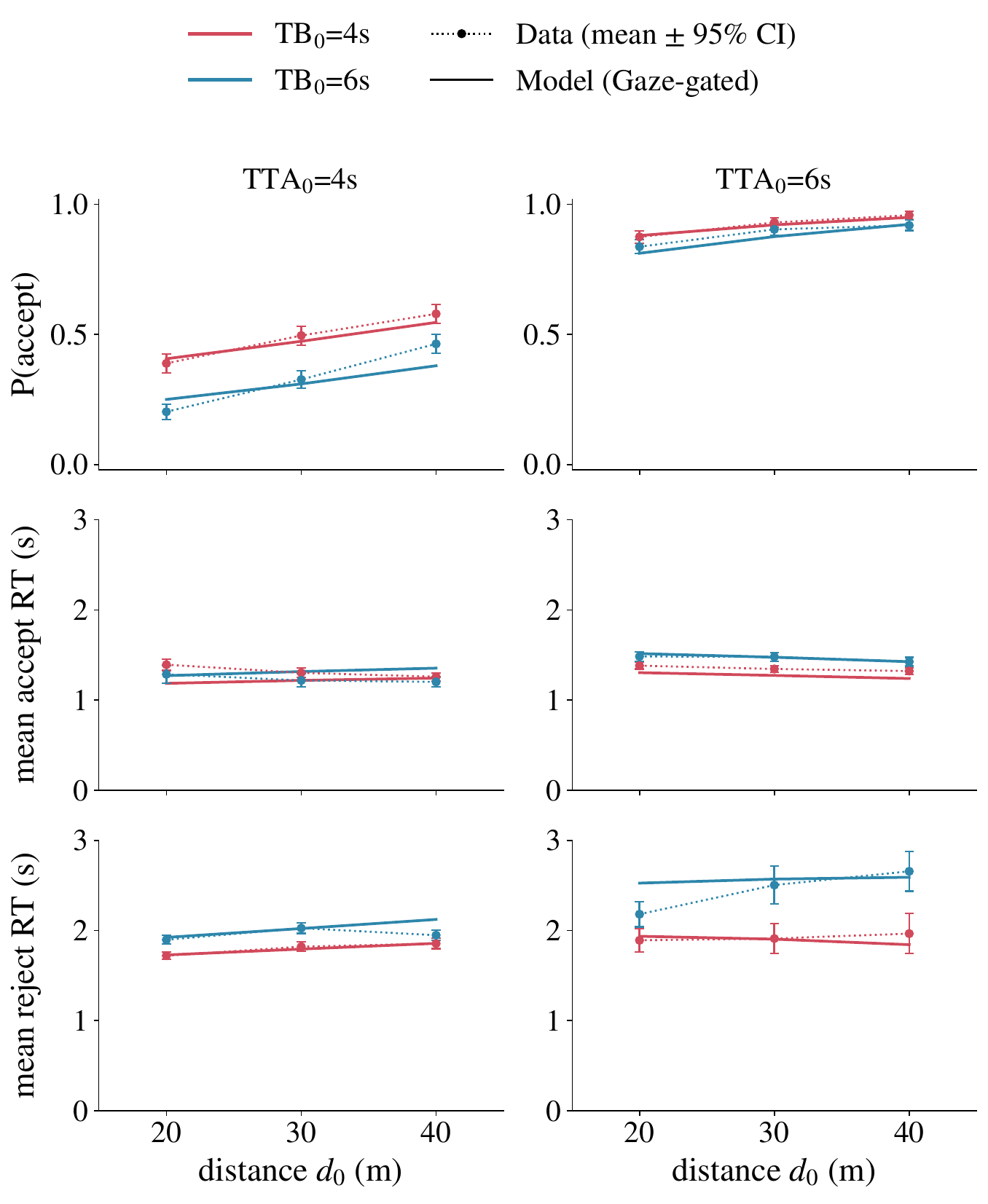}
        \caption{Predictions of the gaze-gated version of model M10 compared with the Now-or-Never data across the 12 conditions. 
        }
        \label{fig:p_rt_vs_d}
    \end{figure}

    \begin{figure*}[!t]
        \centering
        \includegraphics[width=0.95\linewidth]{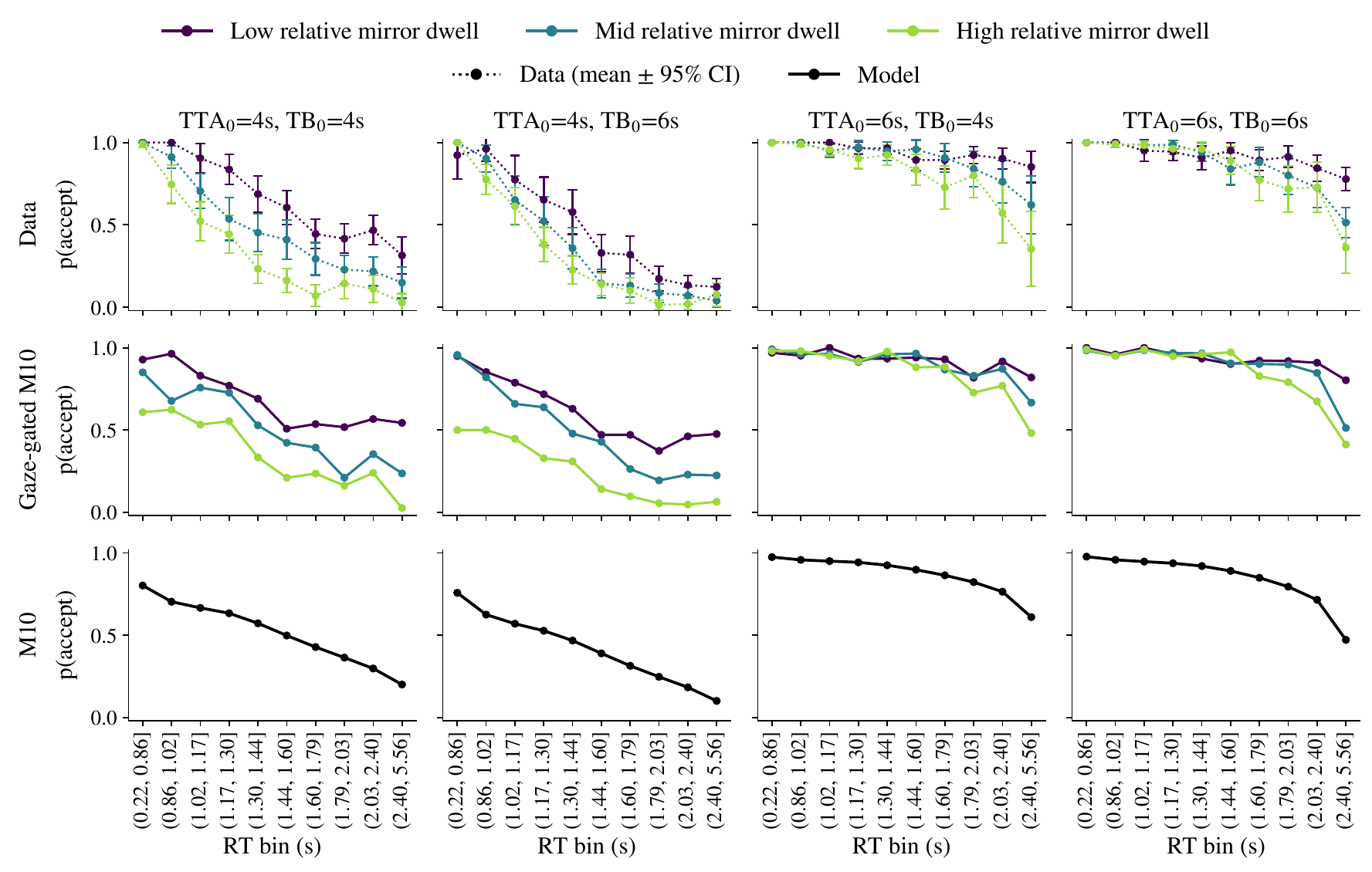}
        \caption{Probability of accepting the gap as a function of relative dwell time on the mirror (defined as the proportion of time until the response spent looking at the side mirror), with a breakdown by response time. Following~\cite{zgonnikov2026now}, RT and relative mirror dwell were split into ten and three equal-sized bins, respectively. Top row: Now-or-Never data (mean $\pm$95\% CI). Middle row: predictions of the gaze-gated model M10 evaluated with exact gaze sequences from the original 8,634 trials in the dataset. Bottom row: predictions of the non-gated model M10.}
        \label{fig:p_vs_RT_mirror_dwell}
    \end{figure*}
    The split critical values were $\theta_{\mathrm{crit},m} = 6.505$ for the mirror and $\theta_{\mathrm{crit},f} = 1.512$ for the front view. Given the TTAs and distances in the experiment, the mirror term was negative in most conditions, so attending to the mirror mostly shifted evidence toward rejecting the gap. The exception was TTA = 6~s, where the mirror term favored accepting early in the trial. In contrast, the front-view term was positive throughout the task and increased as the remaining time budget decreased. The drift sensitivity $\alpha$ approximately doubled relative to M10, likely compensating for the mirror evidence being scaled by the proportion of time the mirror was attended. The boundary parameters, starting-point bias, and non-decision time changed little between the two models.
    
    \subsection{Performance: Decisions and response times}
    \label{subsec:fit}
    The gaze-gated model reproduced the effects of distance, TTA, and time budget on both decisions and RTs across the 12 conditions (Fig.~\ref{fig:p_rt_vs_d}). Most of the larger deviations occurred with the 6~s time budget, in particular in combination with $\mathrm{TTA}_0 = 4$~s.

    \subsubsection*{Decisions} As reported in~\cite{zgonnikov2026now}, the probability of accepting the gap increased with the initial distance and TTA, and decreased with the time budget. The model reproduced the direction and ordering of these effects in all conditions. At $\mathrm{TTA}_0 = 4$~s and $\mathrm{TB}_0 = 6$~s, however, it underestimated the effect of distance: the predicted acceptance probability rose from 0.25 to 0.38 between 20 and 40~m, whereas the observed probability rose from 0.20 to 0.47.

    \subsubsection*{Accept RTs} Mean accept RTs varied little with distance, ranging from approximately 1.2 to 1.5~s across conditions, and most model predictions were within 0.1~s of the observed means. There were two exceptions, both at $\mathrm{TTA}_0 = 4$~s: the model underestimated the accept RT at $\mathrm{TB}_0 = 4$~s and 20~m (1.19~s predicted vs.\ 1.39~s observed) and overestimated it at $\mathrm{TB}_0 = 6$~s and 40~m (1.35~s vs.\ 1.20~s). Unlike $\mathrm{TTA}_0 = 6$~s, the model's predicted RTs increased with distance, whereas the data showed a slight decrease.
    
    \subsubsection*{Reject RTs} The mean reject RTs were longer than accept RTs in all conditions, ranging from approximately 1.7 to 2.7~s, and were longer for the 6~s time budget, particularly at $\mathrm{TTA}_0 = 6$~s. The model reproduced both the overall level of reject RTs and the separation between time budgets. However, the model overestimated reject RTs in two conditions with $\mathrm{TB}_0 = 6$~s: at $\mathrm{TTA}_0 = 6$~s and $d_0=20$~m (2.53~s predicted vs. 2.18~s observed). It also overestimated the reject RT at $\mathrm{TTA}_0 = 4$~s and $d_0=40$~m (2.12~s predicted vs. 1.95~s observed).
    
    \subsection{Performance: Relation between gaze, decisions, and RTs}
    \label{subsec:gwm}
    To test whether the gaze-gated model captures the relation between gaze and choice at the level of individual trials, we evaluated the fitted model with each trial’s own gaze sequence as input to the gate. The predicted gap acceptance probabilities were compared with the data as a function of the proportion of time participants spend looking at the mirror (relative dwell time), with a breakdown per RT bin (Fig.~\ref{fig:p_vs_RT_mirror_dwell}). 
    
    Similar to the original data, the model's predicted probability of accepting the gap decreased with RT in all conditions. Most importantly, at comparable RTs, trials with higher relative dwell time on the mirror led to lower gap acceptance probabilities, qualitatively replicating the effect observed in the data. Both in the model and the data decisions, the separation between trials with low and high relative dwell time on the mirror was largest for $\mathrm{TTA}_0 = 4$~s, while for $\mathrm{TTA}_0 = 6$~s, it was mainly visible in the longest RT bins.

    The model reproduced the decrease with longer RT and the ordering of the three dwell groups in all four conditions. For $\mathrm{TTA}_0 = 6$~s, the predicted separation closely matched the observed one. However, for $\mathrm{TTA}_0 = 4$~s, despite the presence of the qualitative effect of relative mirror dwell on gap acceptance probability, the model overestimated acceptance probability for low-dwell trials at long RTs (approximately 0.5 predicted vs. 0.3 observed) and underestimated it for high-dwell trials at short RTs (approximately 0.6 vs. nearly 1.0).
    
	\section{Discussion and conclusion}
	\label{sec:discussion}
    We developed a drift-diffusion model of merging decisions and extended it with a gaze-dependent gating mechanism to account for previously observed relations between driver attention and decision making. The gaze-gated model fitted decisions and response times better than all variants without gaze, and reproduced the observed relation between mirror glancing and gap acceptance at the level of individual trials.
    
    \subsubsection*{Time budget as evidence and as urgency}
    In driver decision-making literature, time pressure is commonly modeled as collapsing decision boundaries~\cite{bontje2026knowingmoveevidenceaccumulation}: the boundaries start wide and narrow as time runs out. Our results indicate that the time budget also enters the drift rate (with a negative sign). In the model, this term lowers the drift rate at larger time budgets, pulling the evidence away from the upper (acceptance) boundary. This is consistent with the empirical finding that participants accepted the gap less often when more time remained~\cite{zgonnikov2026now}. It is also in line with the suggestion in~\cite{zgonnikov2026now} that drivers with a larger time budget first evaluate the situation before committing to a decision, and the effect diminishes as the end of the merging lane approaches. In our model, the time budget thus shapes both the evidence driving the decision and the amount of evidence required to make it.
    
    \subsubsection*{Source-specific gating}
    Our model assumes that unattended sources of information might not fully contribute to a decision. The parameter estimates of the gaze-gated model provide evidence in favor of this mechanism, but indicate an asymmetry in the source gating. With $\eta_m=0$, the mirror evidence is only counted when it is attended, while the front-view evidence is counted regardless of gaze ($\eta_f\approx1$). One explanation is that the side mirror is small and far from the center of the visual field, so the state of the target-lane vehicle can be perceived only by gazing at it~\cite{callaway2021fixation}. In contrast, the merging lane remains visible in peripheral vision, which provides degraded but useful information about the driving scene~\cite{wolfe2017more, vater2022peripheral, biswas2023characterizing}.
    Existing attentional DDMs outside the driving domain apply a common discounting factor to unattended information~\cite{krajbich2010visual, yang2023dynamic}; our results suggest that discounting can differ between evidence sources within the same decision. Nevertheless, only discount-based gaze gating in the drift rate was tested, while it is possible, for instance, that unattended evidence becomes noisier instead~\cite{Jang2021Optimal} -- testing the latter remains an open question for future work.

    \subsubsection*{Gaze and decisions in individual trials}
    Although the gaze-gated model was fitted using the gaze profiles averaged across trials, it reproduced the trial-level relation between relative mirror dwell and gap acceptance when evaluated with each trial’s own gaze sequence.
    This suggests that the gating mechanism captures more than the average pattern of attention. However, the model underestimated the probability of gap acceptance in early-response trials with relatively high mirror dwell under $\mathrm{TTA}_0 = 4$~s conditions, as attending to the mirror always shifted evidence toward rejecting, since $\mathrm{TTA}(t) + \beta d(t)$ remained below $\theta_{\mathrm{crit},m}$ in these trials. However, in the data, such trials were almost always accepted, suggesting that some participants glanced at the mirror and immediately accepted the gap. As the model was fitted to overall data, a single critical value may not capture such individual differences~\cite{zgonnikov2026now}.
    
    \subsubsection*{Limitations and future work} In this work, we did not model gaze on its own, but treated it as an input to the evidence accumulation process. Therefore, our model cannot establish the mechanisms for reverse effects -- decision affecting gaze: drivers who have almost decided to accept may simply stop checking the mirror. Furthermore, the model was fitted to data pooled across participants, with average gaze curves. Future work should fit individual participants with trial-level gaze. Finally, the dataset used here comes from a video-based task without vehicle control or real risk; the model thus should be further validated in interactive simulators and on-road merging.

    \subsubsection*{Implications for ADAS and ADS} Because gaze can be measured by in-vehicle driver monitoring systems, a gaze-gated model could let an assistance system anticipate the merging decision of its own driver, for example, to time a warning when a driver who has not checked the mirror is likely to accept an unsafe gap. Combined with a model of gaze allocation, it could also generate more realistic merging behavior for simulation-based testing. Finally, gaze-gated models are relevant for the reference models of a careful and competent driver against which ADS performance is benchmarked~\cite{Mattas2022DriverModels, Bargman2025HumanBehaviorModels}. Such reference models typically assume that the driver's eyes are on the hazard~\cite{engstrom2024modeling, Schumann2026}, but in merging even a fully attentive driver must divide gaze between the mirror and the road ahead; a gaze-gated model paired with a competent glance strategy could therefore provide a more realistic reference for when and how such a driver would decide.
    
	\subsubsection*{Conclusion}
	\label{sec:conclusion}
    This study modeled highway merging decisions with a DDM in which the drift rate depends on two spatially separated evidence sources and extended it with a gaze-gating mechanism. The proposed model incorporates the time budget in the merging lane into both the drift rate and the decision boundaries and introduces a distinct discounting weight on each evidence source when unattended. Evaluating the model on thousands of human merging decisions revealed that this provides a better fit to the data compared to the baselines and reproduces the observed relation between mirror dwell and decisions. The fitted model further suggested that evidence about the target-lane vehicle contributed primarily when the side mirror was attended, whereas evidence about the merging lane contributed independently of gaze. These findings suggest that incorporating gaze into cognitive models of driver decisions could improve human behavior models and aid development and testing of ADS and ADAS. 
	
	\section*{ACKNOWLEDGMENTS}
	This work was supported by [supporter], Grant Number [number]. Claude (Anthropic) was used to suggest the structure of sections, provide example phrasing, and edit the manuscript. The authors wrote the initial draft and revised the final text, and take full responsibility for its technical content and analysis.
	
	\bibliographystyle{IEEEtran}
	\bibliography{root} 
	
\end{document}